\documentclass{article}
\usepackage{spconf,amsmath,graphicx,hyperref}
\usepackage{multirow}
\usepackage{tabularx}
\usepackage{pifont}

\newcommand{\tick}{\ding{51}}
\newcommand{\cross}{\ding{55}}

\title{Complete Audio-to-Lead-Sheet Transcription using modular and end-to-end approaches on the new SheetSage-A2LS Dataset}

\name{Alexandre D'Hooge
$^{\sharp,\natural}$ \hspace{.5em} Eoin Cummins${^{\flat,\sharp}}$ \hspace{.5em} Zhongyi Huang${^{\dagger,\sharp}}$ \hspace{.5em} Benjamin Honeray Lee${^{\natural}}$ \hspace{.5em}  Yaolong Ju${^{\sharp,*}}$\thanks{$^*$ Corresponding author, juyaolong@gbu.edu.cn}}
\address{
$^\sharp$Great Bay University, Dongguan, Guangdong, China\\
$^\natural$Tsinghua Shenzhen International Graduate School, Guangdong, China\\
$^\flat$University College Dublin, Dublin, Ireland\\
$^\dagger$Guangxi Normal University, Guilin, China\\
	}
\begin{document}
\ninept
\maketitle
\begin{abstract}
Lead sheets compactly represent a song's melody, chords, and lyrics, yet no existing systems transcribe them completely. We introduce Audio-to-Lead-Sheet (A2LS) transcription, the task of transcribing melody notation, chords, and syllable-aligned lyrics from audio in a single pipeline. We also present SheetSage-A2LS, a dataset containing 5,919 popular music clips (37.5 hours) with real recordings and corresponding lead sheets.
We adopt and compare two complementary A2LS paradigms: a modular pipeline combining audio-to-score transcription, lyrics transcription, forced alignment, and syllable-to-note mapping; and an end-to-end model that directly transcribes complete lead sheets. Our top model adopts the modular pipeline and achieves 19.81\% total Symbol Error Rate, establishing a first benchmark for complete A2LS. Inference code and a demonstration page are publicly available.\footnote{\label{git}\url{https://multimodal-music-research-lab.github.io/Audio-to-Lead-Sheet-Transcription/}}
\end{abstract}
\section{Introduction}
\label{sec:intro}

%\subsection{Background and Motivation}

\begin{figure}[t]
    \centering
    %\fbox{
    \includegraphics[width=.98\linewidth]{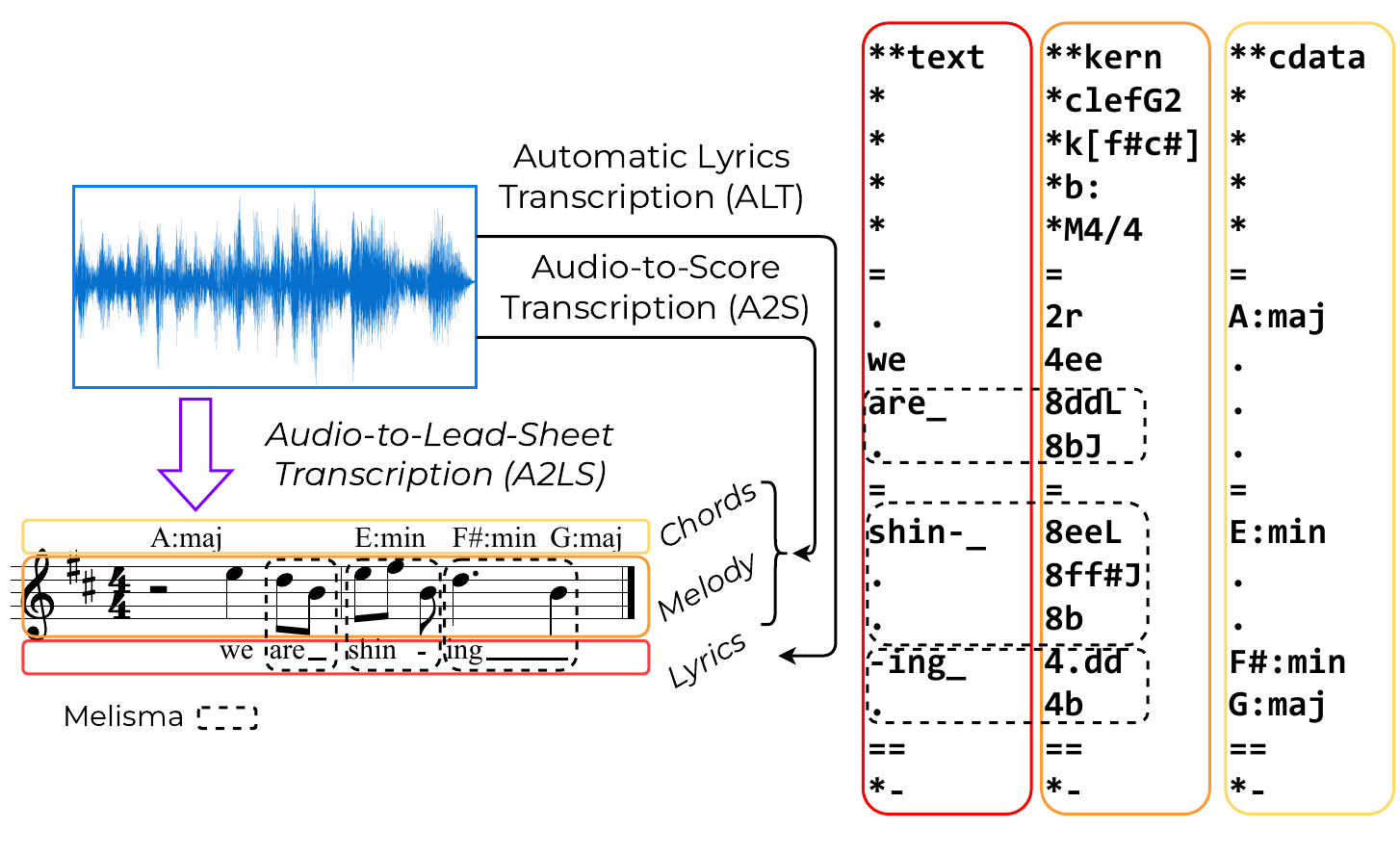}
    %}
    \caption{A lead sheet (left) and its corresponding Kern notation (right), representing the melody as the main staff (middle Kern column, in orange), with the corresponding lyrics below the notes (left Kern column, in red), and the accompaniment chords above (right Kern column, in yellow). Previous work transcribes scores and lyrics separately; A2LS unifies these elements to produce complete lead sheets.}
    \label{fig:teaser}
\end{figure}

In jazz and popular music, musicians commonly use \textit{lead sheets}, a kind of score that compactly represents a tune's melody in modern Western notation, with chords above the staff, and lyrics aligned as syllables below notes (see bottom left of \autoref{fig:teaser}).
Automatically transcribing recordings into lead sheets can support
musicians' learning, documentation, and sharing of new repertoire
\cite{benetosAutomatic2019}. Existing research in this area, however, faces two major limitations.
%Automatically transcribing song recordings into fully formatted lead sheets can therefore assist musicians in their practice, especially since manual transcription is time-consuming and requires significant ear training and practice.

The first limitation is that previous research did not study complete lead sheet transcription with melody, chords, and lyrics.
Audio-to-Score (A2S) transcription converts recordings into
digital scores and has been studied for monophonic and
polyphonic music \cite{romanHOLISTIC2019,alfaro-contrerasTransformer2024c,
rileyReconstructing2024}. 
Recently, it has been applied to lead sheets to transcribe
melody and chords only \cite{cumminsAudiotoScoreTranscriptionUsing2026}.
In parallel, Automatic Lyrics Transcription (ALT) has progressed
through pretrained speech recognition models
\cite{zhuoLyricWhiz2024,cifkaLyrics2024,shiQwen3ASRTechnicalReport2026}. However, these lines of
research remain disconnected, as A2S systems omit lyrics, and ALT systems
do not produce musical scores. A complete lead sheet can be obtained by merging the outputs of A2S and ALT (see left of \autoref{fig:teaser}), and we refer to deriving such lead sheets as Audio-to-Lead-Sheet (A2LS) transcription.% (A2LS) in this paper. %Although both are researched as a whole in \cite{fuentes-martinezAligned2026}, the authors derive digital scores from camera-captured images, not from the audio modality. 

\begin{table}[t]
\ninept
    \caption{Comparison of public datasets for Automatic Lyrics Transcription (ALT), Audio-to-Score transcription (A2S), and Audio-to-Lead-Sheet transcription (A2LS). The table lists modalities available~(\tick) or missing~(\cross): Audio (A), Score (S), and Lyrics (L).} % $(*)$ The duration for TuttiCorpus is an estimate based on the audio chunk duration mentioned in \cite{huTUTTIGeneralizableAudiotoscore2026}.}
    \label{tab:data}
    \centering
    \begin{tabularx}{\columnwidth}{lXXXccc}
    \hline
    Dataset & Task & Files & Hours & A & S & L \\
    \hline
    \hline
    %MusDB-ALT \cite{syedExploiting2025} & ALT & 39 & 2.77 & \tick & \cross & \tick \\
    Jam-ALT \cite{cifkaLyrics2024} & ALT & 79 & 4.72 & \tick & \cross & \tick \\
    DALI \cite{meseguer-brocalCreating2020} & ALT & 7,756 & 488.1 & \tick & \cross & \tick \\
    MUSCAT \cite{galan-cuencaMUSCAT2024} & A2S & 880 & 79.98 & \tick & \tick & \cross \\
    %Chorales \cite{romanHOLISTIC2019} & A2S & 352 & 5.79 & \tick & \tick & \cross \\
    %TuttiCorpus \cite{huTUTTIGeneralizableAudiotoscore2026} & A2S & 363.6k & 1.5k$^*$ & \tick & \tick & \cross \\
    TuttiCorpus \cite{huTUTTIGeneralizableAudiotoscore2026} & A2S & 363.6k & 1.5k & \tick & \tick & \cross \\
    SheetSage-A2S \cite{cumminsAudiotoScoreTranscriptionUsing2026} & A2S & 9,468 & 61 & \tick & \tick & \cross \\
    \hline 
    SheetSage-A2LS (ours) & A2LS & 5,919 & 37.5 & \tick & \tick & \tick \\
    \hline
    \end{tabularx}
\end{table}

The second limitation is the lack of suitable lead-sheet datasets. As summarized in \autoref{tab:data}, no existing public dataset combines audio recordings with complete lead sheets containing aligned melody, chords, and lyrics.
SheetSage-A2S \cite{cumminsAudiotoScoreTranscriptionUsing2026}, for example, was obtained by automatically converting existing SheetSage \cite{donahueMELODY2022}
annotations into 9,468 Kern lead sheets paired with real
popular-music recordings. It provides
aligned melody notation and chords, but no lyrics.
The lack of A2LS data may be due to the time-consuming nature of manually aligning recordings to their transcriptions and lyrics, which limits dataset size \cite{meseguer-brocalCreating2020}.
Prior work has therefore explored fully or semi-automatic ways to create training data. For example, DALI adapts
crowdsourced karaoke annotations and uses a teacher-student model pair to iteratively refine
the alignment of lyrics to audio recordings \cite{meseguer-brocalCreating2020}.
In another approach, TUTTI generates synthetic musical scores and renders them into expressive audio to build A2S pairs at scale
\cite{huTUTTIGeneralizableAudiotoscore2026}.
However, neither method considers complete lead sheets.
%Thus, existing resources are incomplete in at least one required modality or alignment, preventing the construction of full audio-to-lead-sheet examples.

In this paper, we address disjoint A2S and ALT by
introducing the task of \textit{Audio-to-Lead-Sheet transcription}:
the complete transcription of melody, chords, and lyrics from audio into a fully formatted score.
We then address the data limitation by 
designing a reproducible data creation pipeline and use it to assemble and release \textit{SheetSage-A2LS}, a dataset of 5,919 lead sheet
excerpts with aligned lyrics, including 1,050 manually verified samples.
Furthermore, we demonstrate that A2LS can be performed using end-to-end or modular approaches, the latter performing best on SheetSage-A2LS with an overall Symbol Error Rate of 19.81\%.%, over 5 points lower than end-to-end models.

\section{Audio-to-Lead-Sheet Transcription}
\label{sec:a2ls}

Audio-to-Lead-Sheet (A2LS) transcription converts an audio
recording into an aligned representation of melody, chords,
and lyrics.
Unlike
conventional A2S, it must recover lyric content and its alignment
with the notated melody. Unlike ALT,
it must split words into syllables and assign each syllable
to one or more notes. The task consequently requires not only
transcribing melody, chords, and lyrics, but also synchronizing them in a
single score, as illustrated in the left of \autoref{fig:teaser}.

As in previous A2S research \cite{cumminsAudiotoScoreTranscriptionUsing2026, alfaro-contrerasTransformer2024c}, we propose to represent the output score using the Humdrum Kern format
\cite{sappOnline2005} (see \autoref{fig:teaser}, right).
Each tab-separated column describes one component of the lead
sheet, and rows represent successive score positions: a musical event is
written when it begins, while a dot denotes that no new event
begins in that column. This shared structure directly represents
the alignment between notes, chords, and lyrics.
The \texttt{**text} column preserves word and syllable structure, with hyphens marking syllable boundaries (e.g., ``musical'' as \texttt{mu-}, \texttt{-si-}, and \texttt{-cal}). Melismata -- syllables sung over multiple notes \cite{wangMelodyLyricsMatchingContrastive2026} -- are marked with a trailing underscore, followed by dots on subsequent notes. Thus, ``shining'' is encoded as \verb|['shin-_', '.', '.', '-ing_', '.']|.
%The \texttt{**text} column preserves word and syllable structure, with hyphens written on both sides of syllable boundaries to make each 
%syllable's position within a word explicit. 
%For example, ``musical'' is
%encoded as \texttt{mu-}, \texttt{-si-}, and \texttt{-cal}.
%If a syllable is sung over several notes, it forms a melisma \cite{wangMelodyLyricsMatchingContrastive2026}. We encode it by appending an underscore
%to the syllable, and dots occupy the subsequent aligned
%note positions. In \autoref{fig:kern}, ``shining'' spans five notes, three for the first syllable and two for the second. It is therefore written as the following Kern tokens: \verb|['shin-_', '.', '.', '-ing_', '.']|.
This representation captures both linguistic segmentation
and the potentially one-to-many alignment between syllables and
melody notes.

\section{SheetSage-A2LS Dataset Creation}
\label{sec:data}

%\begin{figure}[t]
%    \centering
%    \includegraphics[width=0.99\linewidth,trim={0 0.9cm 0 0},clip]{figs/data-creation-pipeline-v2.drawio.pdf}
%    \caption{Dataset Creation Pipeline}
%    \label{fig:data}
%\end{figure}

%\begin{figure}[t]
%    \centering
%    %\fbox{
%    \includegraphics[width=.58\linewidth,trim={0.6cm 0cm 0.3cm 0.4cm},clip]{figs/kernfile.drawio.pdf}
%    %}
%    \caption{A lead sheet and its corresponding Kern notation. The leftmost column (red) encodes lyrics, the middle one (orange) represents the melody, and the rightmost (yellow) the chords. Hyphens in lyrics encode syllable boundaries, while underscores and subsequent dot tokens encode melismata (in dashed boxes).}
%    \label{fig:kern}
%\end{figure}

\begin{figure*}[t]
    \centering
    %\fbox{
    \includegraphics[width=.90\linewidth,trim={0.6cm 0.5cm 0.6cm 0.25cm},clip]{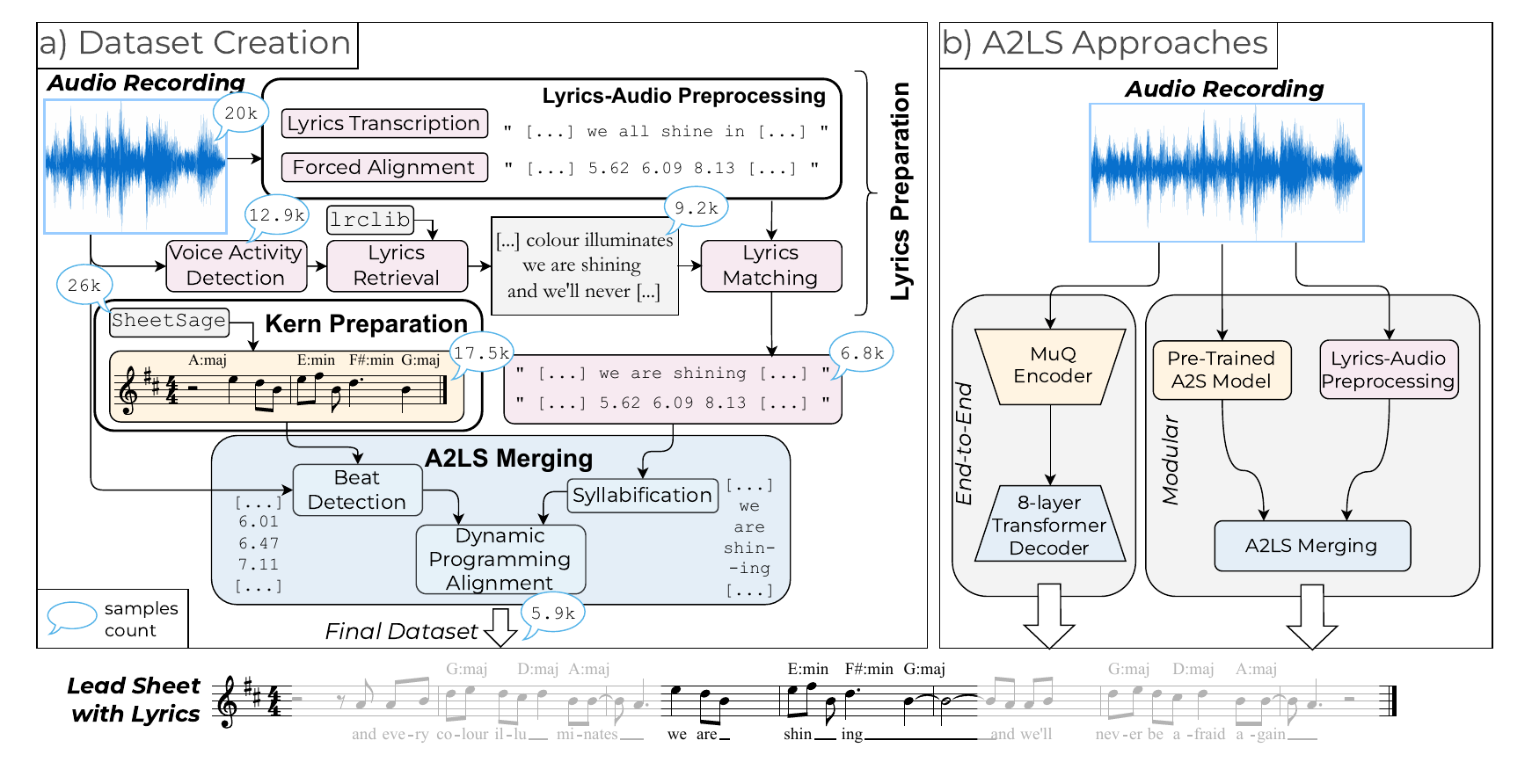}
    %}
    \caption{\textbf{a) SheetSage-A2LS dataset creation pipeline.} \textit{Lyrics preparation} and \textit{Kern preparation} are conducted in parallel and merged in a final \textit{A2LS Merging }step, all of which are detailed in \autoref{sec:data}.
    \textbf{b) A2LS Approaches.} An audio recording is converted to a lead sheet with lyrics either in an end-to-end fashion (left) or with a modular approach (right), detailed in \autoref{sec:method}.}
    \label{fig:pipeline}
\end{figure*}

As discussed in \autoref{sec:intro}, no existing dataset can be used for A2LS.
We therefore assemble the new \textit{SheetSage-A2LS} dataset, through a custom pipeline illustrated in \autoref{fig:pipeline}(a).
This pipeline needs to derive a score representation of melody and chords, which is obtained in a first \textit{Kern Preparation} step. Lyrics for each song are then retrieved, cleaned, and aligned to audio in a \textit{Lyrics Preparation} step. The pipeline finally uses the audio as the temporal reference to align lyric syllables to notes in the last \textit{A2LS Merging} step, to obtain lead sheets with chords, melody, and lyrics.
\\%
\indent
\textbf{Kern preparation.}
We base our dataset on SheetSage 
\cite{donahueMELODY2022}, which contains user-annotated melody
and chords for 26,175 popular music clips, synchronized to YouTube recordings.
We successfully retrieved audio for 20,072 clips.
Following SheetSage-A2S \cite{cumminsAudiotoScoreTranscriptionUsing2026}, we convert SheetSage annotations into Kern lead sheets and resolve melody octaves\footnote{Absolute octave has to be inferred, as discussed in \cite{cumminsAudiotoScoreTranscriptionUsing2026}.} by matching audio-extracted pitches \cite{dongHybrid2026}. Melody and chords are encoded in \texttt{**kern} and \texttt{**cdata} columns, respectively, using key-aware pitch spelling and Harte chord syntax \cite{harteSymbolic2005}, yielding 17,548 octave-corrected lead sheets without lyrics.
\\%
\indent
\textbf{Lyrics preparation.}
To retrieve lyrics for each clip, we first conduct Voice Activity Detection with Essentia’s AudioSet-VGGish
model 
\cite{alonso2020tensorflow} and drop instrumental clips (without vocals), leaving 12,912 clips. 
We then query the %copyright-free 
\texttt{lrclib} database \cite{tranxuanthang_lrclib} for full-song
 lyrics, obtaining 10,417 lyric
files; we keep 9,276
identified as English by \texttt{fast-langdetect} \cite{llmkira_fastlangdetect} 
and leave the extension to other languages for future work.
Lyrics preparation also involves a \textit{Lyrics-Audio Preprocessing} step to
match full lyrics with the actual audio content.
%, because SheetSage transcripts are limited to song excerpts.
We use the preprocessing modules from SoulX-Singer \cite{qianSoulXSinger2026} to conduct \textit{Lyrics Transcription} and \textit{Forced Alignment} and retrieve words with timestamps.
%; SoulX-Singer also outputs melody frequency estimates, which we retain for the next A2LS Merging step.
We then match \texttt{lrclib} lyrics to the transcript using the sliding-window \textit{Lyrics Matching} method from \cite{guptaSEMISUPERVISEDLYRICSSOLOSINGING}, 
selecting the excerpt with the lowest Word Error Rate (WER) -- e.g. restoring ``we all shine in'' to ``we are shining'' in \autoref{fig:pipeline}(a).
 %Finally, we keep 6,811 clips with WER $<$ 50\% and carry forward the alignment timestamps.
%Because SheetSage contains musical excerpts, we cut full-song lyrics using SoulX-Singer transcripts \cite{qianSoulXSinger2026} and sliding-window lyric matching \cite{guptaSEMISUPERVISEDLYRICSSOLOSINGING}. Windows with fewer than four words or Word Error Rate (WER) above 50\% are discarded, retaining 6,811 clips. During lyrics matching, we also preserve the word-level timestamps computed by SoulX-Singer's forced alignment, along with pitch estimates, obtained during the \textit{Lyrics-Audio Preprocessing}.
\\%
\indent
\textbf{A2LS merging.} The previous steps yield clean lyrics as well as a Kern representation of melody and chords.
To produce complete lead sheets, we still need to compute a mapping between word syllables and melody notes, which we implement as a 3-step process. Words are split into syllables, then syllables and notes are aligned to audio timestamps. 
This temporal information is finally used as a reference common-ground to assign notes to syllables, in a one-to-one or many-to-one (for melisma) manner.
\\%
\noindent
\textit{1)~Syllabification.}
As in \cite{wangMelodyLyricsMatchingContrastive2026}, we convert lyrics to phonemes using CMUdict, with \texttt{g2p\_en} as a fallback for unseen words \cite{g2pE2019}.
We then map the phonemes back to characters after isolating syllables (e.g. ``shining'' $\rightarrow$ 
%``\texttt{SHAY1NIH0NG}'' $\rightarrow$ ``\texttt{SHAY1N IH0NG}'' $\rightarrow$ 
``shin-ing'' in \autoref{fig:pipeline}).
Syllable timestamps are derived from SoulX-Singer forced alignment, using linear interpolation for any new syllable.
\\%
\noindent
\textit{2)~Beat Detection.} We derive timestamps for all melody notes using \texttt{madmom} (as in \cite{donahueMELODY2022}) and linear interpolation between beats.
\\%
\noindent
\textit{3)~Dynamic Programming (DP) Alignment.} Singing vocals can have smooth onsets and offsets that make them hard to transcribe as well as align to audio. 
For this reason, mapping syllables to notes only through temporal overlap is not reliable.
We thus design a DP alignment method, which
first applies a global time-shift of up to 1s to the syllables timestamps to maximize syllable-to-note overlap and mitigate possible alignment issues.
Notes are then assigned to the syllable with the least amount of assigned notes, and the largest temporal overlap, in that order of priority.
%We set an exclusion WER threshold
%of 40\% between the resulting \texttt{**text} column and the matched
%lyrics that permits dropping backing vocals’ lyrics but discards samples where the melody transcribes an instrument instead of the lead
%vocals.
\\%
\indent
\textbf{On data quality.}
Assembling data automatically can be error-prone. To guarantee the quality of this dataset,  we defined exclusion thresholds after \textit{lyrics matching} and \textit{A2LS merging} on 100 manually verified songs, ensuring the final lyrics column has $(1-\text{WER}) > 90\%$.
After running the pipeline on all available SheetSage clips, 
 we manually verify all samples in the final validation and test sets (see \autoref{sec:experiments}) to further guarantee research-grade quality of these splits.
\\%
\indent
\textbf{SheetSage-A2LS.}
We ultimately retain 5,919 clips with automatically aligned lyrics, totaling
37.5 hours, out of which 1,050 were manually verified.
%We extended manual verification and correction to the 1,050 files in
%the validation and test sets (see 
%\autoref{sec:experiments}) so they can be used as an A2LS benchmark.
The dataset is shared under a 
CC-BY-NC-SA 4.0 license.\textsuperscript{\ref{git}}

\section{A2LS Approaches}
\label{sec:method}

%\begin{figure}[t]
%    \centering
%    \includegraphics[width=0.85\linewidth,trim={0 1cm 0 0},clip]{figs/a2ls-models-v2.drawio.pdf}
%    \caption{End-to-End and Modular A2LS approaches}
%    \label{fig:a2ls}
%\end{figure}
We consider two complementary approaches for A2LS, illustrated in \autoref{fig:pipeline}(b): end-to-end, and modular.
In the end-to-end approach, the complete lead sheet is transcribed by a single model, while the modular approach uses one branch to transcribe melody and chords, and one branch to transcribe lyrics, combining them afterward. 
These complementary approaches aim to assess whether transcribing lyrics and music jointly affects performance positively (since melody and lyrics are interrelated), or negatively (because the model has to learn both language and musical information).
%Both approaches
%predict a unified Kern representation containing melody, chords, and
%syllable-aligned lyrics, but they differ in how the modalities are combined.
\\%
\indent
\textbf{End-to-end approach.} The end-to-end system extends the best A2S
architecture of \cite{cumminsAudiotoScoreTranscriptionUsing2026} by adding lyrics to the token vocabulary. As illustrated on the left of \autoref{fig:pipeline}(b), the MuQ foundation model
\cite{zhuMuQ2025} extracts features from the audio, which are then decoded by an 8-layer Transformer whose output
vocabulary and projection layer are expanded for lyric tokens.
The limited size of SheetSage-A2LS implies a performance ceiling, but using the state-of-the-art A2S model from \cite{cumminsAudiotoScoreTranscriptionUsing2026} can set a baseline for A2LS.
%, including
%\texttt{<HYPHEN>} and \texttt{<MELISMA>} special tokens.
Because Kern tokenization strategies were shown to impact performance \cite{cumminsAudiotoScoreTranscriptionUsing2026,martinez-sevillaOptical2025}, we compare word-, character-, and
BPE-based \cite{radfordLanguage2019} tokenization of lyrics. %\cite{cumminsAudiotoScoreTranscriptionUsing2026,radfordLanguage2019}.
%The first two are analog to their music counterparts defined in \cite{martinez-sevillaOptical2025}, while BPE is a sub-word tokenization scheme comparable to the ``medium'' tokenizer in \cite{martinez-sevillaOptical2025}.
For the melody and chord columns, we use word-level tokenization as it was shown to perform best in \cite{cumminsAudiotoScoreTranscriptionUsing2026}.
\\%
\indent
\textbf{Modular approach.} This method partly replicates the data creation pipeline, with three main components shown on the right of \autoref{fig:pipeline}(b):
%particularly the ``Lyrics-Audio Preprocessing'' and ``A2LS Merging'' parts, as 
\textit{1) A pretrained A2S model} (we use \cite{cumminsAudiotoScoreTranscriptionUsing2026}) first predicts melody and
chords from audio as a Kern score; 
\textit{2) Lyrics-Audio Preprocessing} implements lyrics transcription\footnote{We first conduct vocal separation using \cite{jensen_melbandroformervocal}.} (we use Qwen3-ASR-1.7B \cite{shiQwen3ASRTechnicalReport2026})
%Vocal separation is applied before ALT, using
%\cite{jensen_melbandroformervocal}. 
and wav2vec2.0-based forced alignment  \cite{pratapScalingSpeechTechnology2024}.
The different model choices compared to \autoref{sec:data} were based on experiments conducted on the validation set of SheetSage-A2LS;
\textit{3) A2LS Merging} is finally done as in \autoref{sec:data}.% We however drop the last rule of DP alignment that inserts missing syllables, because it can degrade syllable-to-note alignment quality when the melody is not perfectly transcribed.

 %Finally, we conduct A2LS Merging as in data creation. The DP alignment is slightly simplified compared to the data pipeline: a global time shift of at most $\pm1$ beat that maximizes syllable-to-note overlap is selected, and syllables are then mapped to notes, with melisma markers added when a syllable spans multiple notes.
%The updates compared to the data pipeline were based on experiments conducted on the validation set of SheetSage-A2LS. 

%to only assign syllables based on temporal overlap with notes, after finding a time shift that maximizes the amount of assigned notes.

\section{Experiments}
\label{sec:experiments}

%\textbf{Data.} We split SheetSage-A2LS into train, validation, and test subsets of 4,869, 547, and 503 clips.
%We manually verified validation and test lead sheets and constructed splits without leakage relative to those of SheetSage-A2S \cite{cumminsAudiotoScoreTranscriptionUsing2026}. For clips absent from SheetSage-A2S, we assigned excerpts from the same song to its existing split; remaining clips were assigned to training.

\textbf{Data.} We split SheetSage-A2LS into 4,869 training, 547 validation, and 503 test clips. Because SheetSage-A2LS is not an exact subset of SheetSage-A2S \cite{cumminsAudiotoScoreTranscriptionUsing2026}, we preserved the SheetSage-A2S split assignments where applicable and assign additional clips to train, unless a clip from the same song is in validation or test. 
\\% 
\indent\textbf{End-to-End models.} For the models retrained on SheetSage-A2LS, we use exactly the same hyperparameters as in \cite{cumminsAudiotoScoreTranscriptionUsing2026}, including learning rate, batch size, loss function, and label smoothing. 
We also implement the same data augmentation strategy, adding 6 variants for each training clip through pitch-shifting and time-stretching.
%For data augmentation, we also followed \cite{cumminsAudiotoScoreTranscriptionUsing2026} and conduct pitch-shift on every clip by $\pm k, k\in\{1,2,3\}$ semitones and transposing the Kern target accordingly. This generates 6 additional variants per clip, which are each randomly time-stretched by a factor $s\in\{0.9,0.95,1.05,1.1\}$. 
Note that this augmentation strategy does not change lyrics.
\\%
\indent
\textbf{Modular pipeline.} The modular system uses the existing
%pretrained
components described in \autoref{sec:method} and requires no training or finetuning.
To compare the contributions of individual components, we
conduct the following experiments (shown in \autoref{tab:a2ls-results}):
we try replacing Qwen3-ASR-1.7B by SoulX-Singer \cite{qianSoulXSinger2026} as a lyric transcription backend, as used during data creation.
We also show performance when replacing the best model from \cite{cumminsAudiotoScoreTranscriptionUsing2026} with the same model retrained on our smaller dataset, with the lyrics removed (E2E no lyrics in \autoref{tab:a2ls-results}).
Finally, we also align lyrics directly to the ground-truth Kern files as an error floor when melody and chords are perfectly transcribed.
\\%
\indent
\textbf{Evaluation metrics.} As in previous A2S research \cite{cumminsAudiotoScoreTranscriptionUsing2026,alfaro-contrerasTransformer2024c,romanHOLISTIC2019}, we report the overall Symbol Error Rate (SER) and Character Error Rate (CER), between predicted and reference Kern files. 
However, because these metrics can appear low simply when Kern files have the expected structure, we also report \textit{CER'}, newly-defined as a ``content-only'' CER that ignores null Kern tokens (dot filler token, as in \autoref{fig:teaser}) as well as any structural Kern tokens (start with \texttt{=}, \texttt{!}, or \texttt{*}).
%It is computed as the number of insertions, deletions, and substitutions required to convert one sequence into the other, and normalized by the length of the reference.
%For SER, evaluation is done at the kern symbol level, e.g. \verb|shin-_|, \verb|8eeL|, or \verb|E:min|. For CER, each symbol is further split into individual characters, which exposes minor errors such as lyric spelling, melody octave, and chord-extension mistakes. 
We also report those scores on melody, chords, and lyrics columns individually.

\begin{table*}[t]
\ninept
\centering
    \caption{SER, CER', and CER percentage values on the test set of SheetSage-A2LS for the proposed configurations. Best values are in \textbf{bold}, second-best are \underline{underlined} (GT configurations excluded). The first three rows are end-to-end (E2E) models with different tokenization schemes; the next three are modular  architectures, named per the A2S and ALT models they use (SXS: SoulX-Singer, QW3: Qwen3-ASR-1.7B); configurations of the last two rows skip the A2S model and the ground-truth (GT) Kern files are used directly.}
    \label{tab:a2ls-results}
    \begin{tabular}{|l|l|ccc|ccc|ccc|ccc|}
    \hline
    \multicolumn{2}{|c|}{\multirow{2}{*}{Configuration}} & \multicolumn{3}{c|}{Total} & \multicolumn{3}{c|}{Melody} & \multicolumn{3}{c|}{Chords} & \multicolumn{3}{c|}{Lyrics} \\
    \cline{3-14}
    \multicolumn{2}{|c|}{} & SER & CER'& CER & SER & CER' & CER & SER & CER' & CER & SER & CER' & CER \\
    \hline
    \multirow{3}{*}{\rotatebox[origin=c]{90}{E2E}} & Character Tokenization & 25.11  & 48.43 & 33.83  & 42.58  & 35.18 & 32.26  & 22.59  & \underline{39.29} & 33.70  & 51.58 & 59.21 & 50.54  \\
    & Word Tokenization & 25.98 & 50.45 & 35.11  & 44.16  & 36.92 &   33.43  & 23.55 & 40.50 &35.13 & 52.63& 61.87 & 52.70  \\
    & BPE Tokenization & 26.21& 50.07 &  35.08 & 43.69 & 36.04 & 32.87  & 24.10& 41.78 & 35.59  & 52.53 & 61.15 & 52.40  \\
    \hline
     \multirow{5}{*}{\rotatebox[origin=c]{90}{Modular}} & E2E no lyrics + QW3 & 22.40 & \underline{38.83} & 29.37  & \underline{41.68}& \underline{34.89} & \underline{31.82}  & \underline{22.09} & \textbf{37.49} & \underline{33.43} & \underline{35.71} & \underline{23.28} &\underline{26.01}\\
    & \cite{cumminsAudiotoScoreTranscriptionUsing2026} + SXS & \underline{21.20} & 41.24 & \underline{27.80}  & \textbf{36.21} & \textbf{30.96} & \textbf{24.87}  & \textbf{20.14}& 39.71 & \textbf{28.03}  & 38.49 & 29.76 &  31.44 \\
    & \cite{cumminsAudiotoScoreTranscriptionUsing2026} + QW3 & \textbf{19.81}& \textbf{35.18} & \textbf{24.42}  & \textbf{36.21}& \textbf{30.96} & \textbf{24.87}  & \textbf{20.14}& 39.71 & \textbf{28.03}  & \textbf{31.77}& \textbf{22.12} &  \textbf{23.84} \\     % final
    \cline{2-14}
     & GT-Kern + SXS \cite{qianSoulXSinger2026} & - & -& - & - & - & - & - & - & - & {27.66} & 24.01 & 24.23 \\ 
    & GT-Kern + QW3 \cite{shiQwen3ASRTechnicalReport2026} & - & - & - & - & - & - & - & - & - & 18.01 & 13.89 & {13.96} \\ % final
    \hline
    \end{tabular}
\end{table*}

\section{Results and Discussion}
\label{sec:results}

%We evaluate both approaches described in \autoref{sec:results} on SheetSage-A2LS. 
\textbf{Overall performance.} The results are reported in \autoref{tab:a2ls-results}.
%All reported scores are computed on the held-out test set.
%For the end-to-end models, output scores are generated using greedy decoding. In the modular pipeline, all components behave deterministically, 
%either by design or using greedy decoding.
Best performance is achieved by the modular approach using the pretrained A2S model from \cite{cumminsAudiotoScoreTranscriptionUsing2026} with Qwen3-ASR transcription. 
It outperforms end-to-end models by over 5 points on total SER, the biggest improvements coming from the lyrics column.
All modular configurations show lower lyrics SER, CER', and CER, highlighting the difficulties of the end-to-end models in transcribing lyrics.%, especially using a relatively small dataset, SheetSage-A2LS, for training. 
\\%
\indent
\textbf{Melody transcription importance.}
We nonetheless observe that lyrics performance of the modular approaches is highly impacted by the quality of the underlying melody transcription, as
aligning Qwen3-ASR lyrics to ground-truth Kern files reduces SER by over 10 points compared to imperfect A2S.
Indeed, an imperfect melody can lead to misaligned lyrics or entirely skipped words. While the former has almost no impact on CER' that skips structural tokens, the latter leads to worse SER, CER', and CER.
%This is also supported by lyrics CER' being lower than CER for modular approaches, as CER' discards structural tokens that indicate misalignments.
%These stacked penalties are also discussed in \autoref{sec:qualitative}.
%End-to-end approaches could reduce those stacked errors but currently underperforms.
\\%
\indent
\textbf{Lyrics transcription complexity.}
The ``E2E no lyrics'' modular configuration 
was trained on SheetSage-A2LS to predict Kern files with only chords and melody, with lyrics transcribed by Qwen3-ASR added during \textit{A2LS merging}. 
In comparison, end-to-end models are trained on SheetSage-A2LS to transcribe melody, chords, and lyrics. 
The worse performance of all end-to-end models compared to the ``no lyrics'' variant
suggests that joint optimization over natural language and musical representations may introduce learning interference during training. Another likely explanation is that the dataset size does not allow learning lyrics transcription from scratch.
\\%
\indent
\textbf{Tokenization and end-to-end limitations.}
In terms of tokenization, the smaller vocabulary of the character-level model leads to slightly better performance, followed by BPE despite its large vocabulary.
%and manual inspection of the results shows that the MuQ-extracted features embed some lyric information. 
Performance on lyrics is nonetheless sub-par, and future end-to-end A2LS models could likely benefit from dedicated language pre-training, or finetuning existing language encoders/decoders.

\section{Qualitative Analysis}
\label{sec:qualitative}

\begin{figure}[t]
    \centering
    %\fbox{
    \includegraphics[width=0.76\linewidth,trim={0.80cm 1cm 0.70cm 1.25cm},clip]{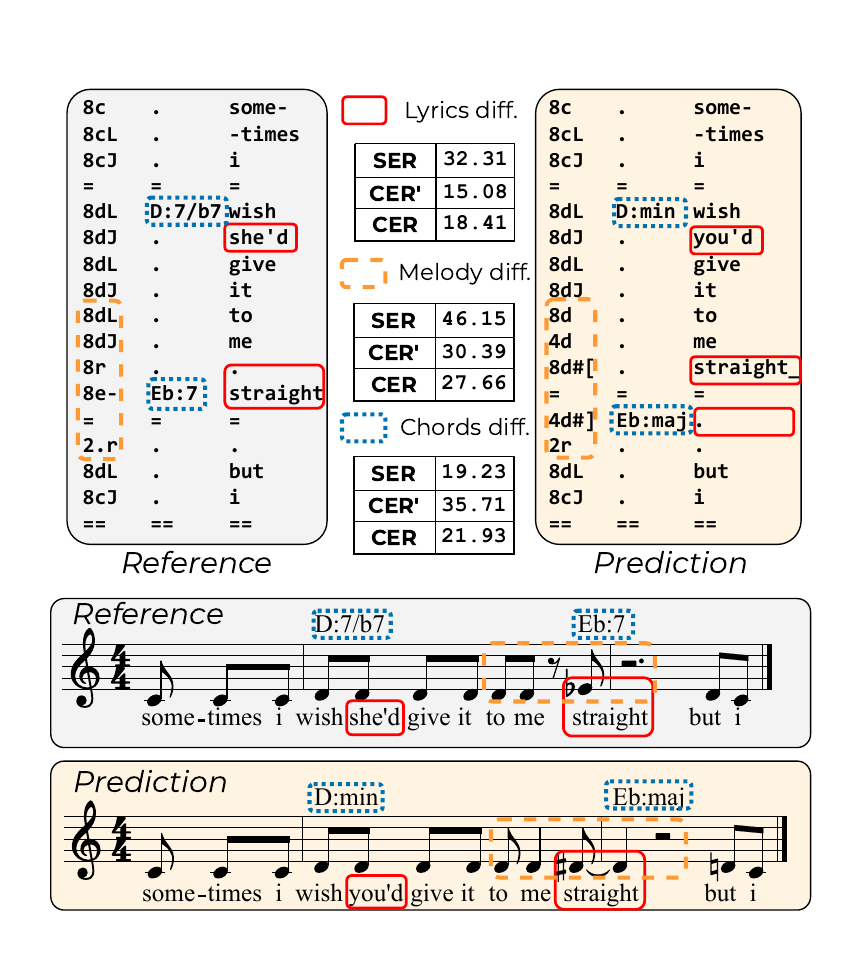}
    %}
    \caption{Kern transcriptions -- bar 10 (last three eighth notes) to bar 12 of \textit{Gitchee Gitchee Goo} from \textit{Phineas and Ferb} -- from SheetSage-A2LS (reference) and the best modular implementation (\cite{cumminsAudiotoScoreTranscriptionUsing2026} + Qwen3-ASR-1.7B, prediction). The error values reported are for the full sample (16 bars).}
    \label{fig:example}
\end{figure}

In \autoref{fig:example}, we show a test-set excerpt,
with corresponding error values, when transcribed by our best modular approach (\cite{cumminsAudiotoScoreTranscriptionUsing2026} + Qwen3-ASR-1.7B), compared to the reference. 
Regarding chords, both labels have incorrect quality, but correct root notes.
%These mistakes only increase chord SER lightly, but are more heavily penalized in CER'.
%
Regarding melody and lyrics, the melody is overall well predicted but shows duration errors that also affect neighboring rest notes, such as the last \textit{D} note of bar 2 extended from an eighth note to a quarter note. 
These melody errors lead to mistakes in the lyrics column as well, as the \verb|'me . straight'| sequence in the reference is changed to \verb|'me straight_'| in the prediction, even though the words' onsets are correct. 
This illustrates the limits of using only SER and CER to evaluate A2(L)S models, as errors can stack across columns, despite almost identical lyrics between reference and prediction. This is partially redeemed by CER', but new metrics for detailed evaluation of A2(L)S can be valuable for future work. 
The overall transcription is nonetheless correct on main elements such as the key and rhythm signatures, or barlines and structure, and would  require minimal edits by a musician to be accurate.
%Future work should explore extending more detailed metrics such as MV2H \cite{alfaro-contrerasTransformer2024c} to A2LS.
%Designated metrics for the lyrics column should also be studied, as the SER penalizes \texttt{straight\_} for the melisma marker identically to \texttt{she'd} wrongly transcribed as \texttt{you'd}.

\section{Conclusion}
This paper introduced Audio-to-Lead-Sheet transcription, which jointly recovers melody, chords, and lyrics from audio. To support this task, we created SheetSage-A2LS, comprising 5,919 popular-music excerpts (37.5 hours), with 1,050 validation and test examples manually corrected and verified. Experiments established the first benchmark for complete A2LS and showed that a modular pipeline combining pretrained audio-to-score and lyrics-transcription systems performs best, reaching 19.81\% total SER. Results also identify lyrics and their alignment to melody as the main remaining challenges. In future work, we will explore ways to improve the end-to-end approaches, for instance by using a dedicated encoder and decoder for lyrics, as well as increasing the size of the dataset.

\textbf{Acknowledgments.}
The computational resources are supported by SongShan Lake HPC
Center (SSL-HPC) at Great Bay University.
The authors thank Dr. Jiajun Deng and Pr. Zhiyong Wu for insightful discussions. 
\bibliographystyle{IEEEbib}
\ninept
\bibliography{strings,refs}

\end{document}